\documentclass[journal]{IEEEtran}
\usepackage{amsmath,amssymb,amsthm,mathtools,bm}
\usepackage{graphicx}
\usepackage{cite}
\usepackage{enumitem}
\usepackage{algorithm}
\usepackage{algpseudocode}
\usepackage{booktabs}
\usepackage{url}
\theoremstyle{plain}
\newtheorem{theorem}{Theorem}
\newtheorem{proposition}{Proposition}
\newtheorem{lemma}{Lemma}

\newtheorem{definition}{Definition}
\newtheorem{remark}{Remark}

\newcommand{\C}{\mathbb C}

\newcommand{\calM}{\mathcal M}
\newcommand{\calK}{\mathcal K}
\newcommand{\calA}{\mathcal A}
\newcommand{\bfa}{\bm a}
\newcommand{\bfH}{\bm H}
\newcommand{\bfW}{\bm W}
\newcommand{\bfI}{\bm I}
\newcommand{\bfD}{\bm D}

\newcommand{\bfF}{\bm F}
\newcommand{\bfG}{\bm G}
\newcommand{\bftau}{\bm\tau}
\newcommand{\tr}{\operatorname{tr}}

\title{Realizing Cooperation in Mobile Distributed MIMO: Games and Incentives}
\author{Yewen Cao and Mengxin Wang%
\thanks{Y. Cao is with the State Key Laboratory of Internet of Things for Smart City, University of Macau, Macao, China.}%
\thanks{M. Wang is with the Department of Mathematics, Harbin Institute of Technology, Weihai, China, and the Faculty of Information Science and Computing, University of Macau, Macao, China.}%
}

\begin{document}
\maketitle
\bstctlcite{MDMIMOBSTcontrol}

\begin{abstract}
Mobile distributed multiple-input multiple-output (MD-MIMO) can assemble coherent arrays from wirelessly connected radio units (RUs), including independently owned devices. In such networks, identifying a beneficial RU group does not ensure that its owners will cooperate. We develop a game-theoretic framework for realizing distributed cooperation when radio resources are autonomously controlled. In a two-phase downlink, shared multicast fronthaul airtime and coherent access transmission make RU contributions depend on group composition. We characterize collective-only cooperation, where a group improves service although every proper subgroup fails to do so. This physical complementarity can create a formation gap under public marginal-contribution payments: a stable group may remain unreachable through profitable unilateral entry. Overlapping marginal contributions can also make public payments expensive. To address these difficulties, we develop conditional recruitment with either a uniform marginal-contribution coefficient or individualized payments, characterizing feasible cooperation under owner costs, operator profitability, payment budgets, and shared RU energy constraints. For a fixed RU assignment, joint airtime and individualized compensation reduce to linear programming. Numerical results show that coordinated recruitment can realize profitable arrays missed by decentralized entry, while individualized compensation changes which RU groups are recruited. These findings show that participation mechanisms shape the distributed arrays a network can actually deploy.
\end{abstract}


\section{Introduction}
\IEEEPARstart{D}{istributed} multiple-input multiple-output (MIMO) extends multi-antenna transmission beyond the physical dimensions of a single array. By allowing geographically separated radios to cooperate, distributed MIMO (D-MIMO) provides spatial diversity and multiplexing gains without concentrating all antennas at one site \cite{Madhow2014}. Cell-free massive MIMO has extended this principle through user-centric cooperation among distributed access points (APs) \cite{Ngo2017,Bjornson2020Scalable}, while mobile virtual arrays can adjust their composition as nodes move \cite{ZhengHaas2017}. Mobile distributed MIMO (MD-MIMO) takes a further step by connecting mobile or portable radio units (RUs) to a base station (BS) through wireless fronthaul \cite{Bondada2024,Said2026}. Radios on vehicles, aerial platforms, and capable user devices can then join distributed arrays as service demands and network conditions change. Rather than relying on a permanently deployed set of antennas, an MD-MIMO network can assemble the array that serves a particular communication task.

This deployment flexibility comes with a distinctive requirement for cooperative downlink transmission. Before a mobile RU can assist the BS in transmitting user data, it must first obtain that data over the wireless fronthaul. Accordingly, the MD-MIMO downlink considered here proceeds in two phases: the BS multicasts a common payload to participating RUs, after which the BS and those RUs coherently transmit the payload to the destination user equipment (UE) \cite{Bondada2024,Liang2026}. Both phases draw airtime from the same service interval. Adding an RU can improve coherent transmission to the UE, but also introduces another receiver that must decode the fronthaul multicast. A larger array therefore offers more potential access gain without necessarily providing a higher end-to-end rate. The value of recruiting a particular RU depends on the other radios in the array and on the time shared between the two phases.

Mobility also creates opportunities to recruit radios that the network does not own. A vehicle, drone, or user device may be available to act as an RU, but its owner retains control over whether it participates. Assisting the BS consumes energy and may conflict with the device's other uses. Each owner consequently weighs the offered compensation against its participation cost and decides which UE services, if any, to support. The BS may identify an RU group capable of improving end-to-end service, yet that group becomes an operational array only if its owners agree to cooperate. Identifying a beneficial array and actually forming it are therefore distinct problems.

This distinction makes RU recruitment a strategic problem. The benefit created by one owner's participation depends on which other owners join, while each owner's decision depends on the compensation supported by that benefit. Game theory is therefore needed to characterize the autonomous participation decisions, the RU groups they can sustain, and the incentives through which valuable cooperation can be realized. It is the combination of group-dependent wireless gains and independently controlled resources that makes these strategic interactions central to MD-MIMO cooperation among independently owned RUs.

The consequences can be seen even with a small candidate group. Two RUs may together provide enough coherent gain to justify sharing the payload, although neither would improve the end-to-end rate when recruited alone. Under a payment based on the incremental value of joining the current group, neither owner may wish to enter first, even if the completed group could compensate both owners. Recruiting them together can overcome this coordination obstacle, but only if the resulting service gain can fund their payments and energy expenditure.

These outcomes expose three connected challenges in realizing MD-MIMO cooperation. The first is to determine the value created by an RU group. Wireless fronthaul imposes a shared airtime cost, whereas coherent access gain depends on the participating radios. These opposing effects make the end-to-end value generally nonadditive. In particular, a complete group may outperform direct BS transmission even when none of its proper subgroups does, including when each subgroup can optimize its own fronthaul airtime. This collective-only cooperation reflects a form of complementarity at the group level. At the same time, the multicast bottleneck can make some additional RUs detrimental. Establishing when cooperation creates value therefore requires accounting for both transmission phases and the composition of the entire group.

The challenge then extends from valuing a group to forming it through individual decisions. Suppose the BS announces a common tariff that rewards each owner according to its marginal contribution to the current RU group. A device that creates no benefit by joining an empty group may receive too little to cover a positive participation cost, although the same device can receive a positive reward in a completed group. As a result, a group may be stable once assembled but unreachable through profitable unilateral entry. This formation gap is particularly relevant when cooperation has value only collectively: the same complementarity that makes a completed array attractive can prevent its owners from joining one at a time.

Even when entry can be coordinated, the cooperation must remain economically feasible. Under public marginal-contribution payments, the losses caused by the hypothetical withdrawal of different owners can overlap, making their combined compensation large relative to the value created by the group. Conditional recruitment can resolve the entry problem, but its payments must fit the BS's budget and preserve operator profitability. Each owner must also recover its participation cost while respecting its energy budget. Fronthaul reception and coherent access transmission consume time and energy differently, so the airtime allocation affects both delivered rate and the cost of securing participation. When an RU assists multiple UEs, its shared energy budget further couples the decisions. A physically beneficial group, a strategically stable group, and an economically executable group need not be the same.

These questions draw upon two established strands of wireless cooperation research. Recent MD-MIMO studies have investigated cooperative downlink and uplink transmission \cite{Liang2026,BondadaUplink2025}, channel aging and prediction \cite{Saeed2026,Bondada2025}, synchronization \cite{BondadaClock2025}, and practical implementations \cite{LiangSDR2025,SafavinejadTVT2026}. Work on D-MIMO and cell-free networks has examined user-centric clustering, fronthaul-aware grouping, AP activation, and antenna selection \cite{Ajmal2025,Pereira2026Pixel,Tung2026,Wang2026}, including game-theoretic AP selection \cite{Wei2022APGame}. On the strategic side, coalitional game theory has been applied to self-organizing virtual MIMO under cooperation costs \cite{Saad2009,SaadTutorial2009,Vaca2015}, while incentive mechanisms have been studied for relays and autonomous participants \cite{Hu2013,Canzian2013,Soorki2018}. Wireless fronthaul resource allocation and energy consumption have also been considered in related distributed systems \cite{Demirhan2022,Topal2026,Topal2024Energy,Jayaweera2024}. For MD-MIMO networks recruiting independently owned RUs, these physical and strategic considerations are closely linked. The same two-phase transmission mechanism determines both the value of an RU group and the compensation available to bring its members together.

We develop a game-theoretic framework that connects these aspects of MD-MIMO cooperation, from group-dependent cooperation value to noncooperative participation and coordinated recruitment. Our main contributions are summarized as follows.
\begin{itemize}[leftmargin=0.45cm]
\item We characterize the end-to-end value of RU cooperation under multicast fronthaul and coherent access. Exact admission conditions distinguish separately optimized airtime allocations from the fixed schedule announced to participating owners. We derive necessary and sufficient conditions for collective-only cooperation for groups of arbitrary size, identifying when a useful array has no useful proper subgroup.

\item We formulate independent RU-owner participation under marginal-contribution payments as a finite noncooperative game and establish an exact-potential representation of its best responses. We show that a minimal useful group can exhibit a formation gap: it can be stable when complete but unreachable through profitable unilateral entry. We also characterize the overlapping removal contributions that can make public marginal-contribution payments expensive.

\item We design coordinated recruitment based on binding conditional commitments, using either a common marginal-contribution coefficient or individualized payments. We characterize feasible cooperation under owner participation costs, operator profitability, payment budgets, and shared RU energy constraints. The resulting economic cooperation window links fronthaul airtime to implementable cooperation. For any fixed RU assignment, joint airtime allocation and individualized-payment optimization reduce to a linear program.
\end{itemize}

Numerical results illustrate collective-only cooperation and the associated formation gap under practical channel configurations. Coordinated recruitment can realize profitable distributed arrays that unilateral participation fails to assemble, while individualized compensation improves operator utility under constrained payment budgets. These findings connect the attainable gains of MD-MIMO with independently owned RUs to the incentives and resource constraints governing whether its distributed arrays can actually form.

\section{System Model}
\begin{figure}[!t]
\centering
\includegraphics[width=\columnwidth]{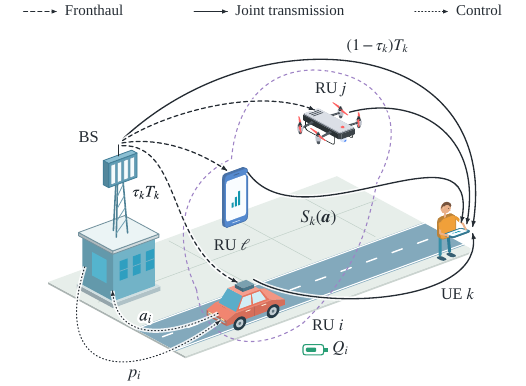}
\caption{Voluntary cooperation among mobile RUs. For cooperative service, the BS distributes a common payload through wireless fronthaul, after which the participating RUs perform coherent joint transmission with the BS. RU owners independently decide whether to supply radio resources.}
\label{fig:scenario}
\end{figure}

We consider an MD-MIMO downlink in which a BS serves multiple UEs with possible assistance from mobile RUs. Each candidate RU is controlled by a distinct owner. The network contains $M$ candidate RUs and $K$ destination UEs, indexed by $\calM=\{1,\ldots,M\}$ and $\calK=\{1,\ldots,K\}$, respectively. As illustrated in Fig.~\ref{fig:scenario}, these RUs connect to the BS through wireless fronthaul and can cooperate with it as a distributed transmit array.

\subsection{Cooperation Model}
The BS schedules downlink service over a short planning frame. Each UE $k\in\calK$ is assigned a payload interval of duration $T_k$, with nonoverlapping intervals for different UEs. Thus, only one UE is served at a time, although multiple RUs may assist that UE and an RU may assist several UEs in their respective intervals. The UE transmissions can be evaluated separately, but an RU assisting several UEs must share its limited device resources across those tasks.

Candidate RUs may be carried by handsets, vehicles, or other mobile platforms. As participation consumes their radio resources, each owner independently chooses the UE tasks it is willing to support. Let $\bfa=(a_1,\ldots,a_M)$ be the participation profile, where $a_i\subseteq\calK$ contains the tasks accepted by RU $i$. The recruited group for UE $k$ is
\begin{equation*}
S_k(\bfa)=\{i\in\calM:k\in a_i\}.
\end{equation*}
When $S_k(\bfa)=\varnothing$, the BS serves UE $k$ directly throughout $T_k$. In particular, the empty profile $\bfa^{\varnothing}=(\varnothing,\ldots,\varnothing)$ corresponds to direct BS transmission for every UE.

For a nonempty group $S_k(\bfa)$, service proceeds in two phases: the BS first distributes the UE's common payload to the selected RUs through wireless fronthaul, and the BS and those RUs subsequently perform coherent joint transmission (CJT) to the UE \cite{Bondada2024,Liang2026}. Both phases share the assigned interval $T_k$. A fraction $\tau_k\in(0,1)$ is used for fronthaul and the remaining fraction $1-\tau_k$ for CJT. Write $\bftau=(\tau_1,\ldots,\tau_K)$. These fractions can be chosen separately because the UE intervals do not overlap. Recruiting an RU therefore changes both the distributed array available for access transmission and the fronthaul required to supply its data. In comparing participation profiles, the payload durations $T_k$, bandwidth $B_{\mathrm{ch}}$, and per-node radio-frequency (RF) power limits remain fixed. The BS announces $\bftau$ before the owners choose their task sets, and the announced fractions remain fixed during these participation decisions.

The effective fronthaul and access channels are treated as constant within each planning frame. Updated channel state information (CSI) may be used to reconsider participation between frames \cite{ZhengHaas2017}. The BS has the effective CSI needed to evaluate candidate links and compute access precoders, whose coefficients are conveyed to recruited RUs during a reserved control interval. Participating transmitters maintain the timing, frequency, and phase synchronization required for CJT \cite{Bondada2025,BondadaClock2025,Merlo2026}. The payload intervals $T_k$ exclude reserved time for CSI acquisition, synchronization, and participation signaling. Their incremental device energy and BS coordination costs are included in the cost model below.

\subsection{Two-Phase Transmission}
For a scheduled UE $k$, let $S=S_k(\bfa)$ for brevity. In the link model, index the BS by $0$ and the RUs by $i\in\calM$. Let $n_0$ be the number of BS transmit antennas and $r$ the number of receive dimensions at each UE, with $1\le r\le n_0$. Both phases use $r$ jointly coded spatial streams, corresponding to the $r$ UE receive dimensions.

\subsubsection{Wireless Fronthaul} For a nonempty group $S$, every participating RU must decode the same common message. Let $n_i^{\mathrm{fh}}$ be the number of receive antennas at RU $i$. Denote the BS-to-RU channel by $\bfG_{0i}^{\mathrm{fh}}\in\C^{n_i^{\mathrm{fh}}\times n_0}$, and assume spatially white fronthaul noise with variance $\sigma_{i,\mathrm{fh}}^2$ per receive antenna. With BS RF power $P_0$, the BS uses a jointly coded $r$-stream Gaussian input with precoder $\bfF\in\C^{n_0\times r}$ satisfying $\|\bfF\|_F^2\le1$. 
Since all selected RUs decode the same common message, the supported fronthaul spectral efficiency, in bit/s/Hz, is
\begin{equation}
\begin{aligned}
F(S)&=\max_{\|\bfF\|_F^2\le1}\min_{i\in S}
\log_2\det\Big(\bfI_{n_i^{\mathrm{fh}}}\\
&\quad+\frac{P_0}{\sigma_{i,\mathrm{fh}}^2}
\bfG_{0i}^{\mathrm{fh}}\bfF\bfF^H(\bfG_{0i}^{\mathrm{fh}})^H\Big),
\end{aligned}
\label{eq:multicast}
\end{equation}
for $S\ne\varnothing$.
This is a common-message multicast formulation \cite{Jindal2006,Sidiropoulos2006}, with the BS precoder selected for the participating receivers. Because an added RU introduces another decoding constraint, $F(S_2)\le F(S_1)$ for $S_1\subseteq S_2$.

\subsubsection{Coherent Joint Transmission} Following fronthaul decoding, the BS and the RUs in $S$ transmit the same message as a coherent access waveform. Let $\bm s_k\sim\mathcal{CN}(\bm0,\bfI_r)$ denote the jointly coded Gaussian access streams. For each transmitting node $i\in\{0\}\cup\calM$, let $\bfH_{ik}\in\C^{r\times n_i}$ denote its access channel to UE $k$, where $n_i$ and $P_i$ are its transmit-antenna count and RF output power, respectively. The noise variance per UE receive dimension is $\sigma_k^2$. To compare RU groups under fixed per-node RF powers, we adopt normalized local matched precoding based on each node's access channel \cite{Ngo2017}. The local precoder and the noise-normalized effective channel contribution are
\begin{align*}
\bfW_{ik}&=\frac{\bfH_{ik}^{H}}{\|\bfH_{ik}\|_F},\\
\bfD_{ik}&=\frac{\sqrt{P_i}}{\sigma_k}\bfH_{ik}\bfW_{ik}
=\frac{\sqrt{P_i}\,\bfH_{ik}\bfH_{ik}^{H}}
{\sigma_k\|\bfH_{ik}\|_F}\succeq\bm0.
\end{align*}
The precoder and contribution are set to zero for a zero access channel. For every nonzero channel, $\tr(\bfW_{ik}\bfW_{ik}^{H})=1$, so a transmitting node uses its specified RF power $P_i$.

With coherent phase alignment, the effective access channel and received signal are
\begin{align*}
\bfD_k(S)&=\bfD_{0k}+\sum_{i\in S}\bfD_{ik},\\
\bm y_k&=\sigma_k\bfD_k(S)\bm s_k+\bm n_k,
\end{align*}
where $\bm n_k\sim\mathcal{CN}(\bm0,\sigma_k^2\bfI_r)$. The achievable access spectral efficiency under joint decoding and known effective CSI is
\begin{equation*}
A_k(S)=\log_2\det\!\left(\bfI_r+\bfD_k(S)\bfD_k(S)^H\right).
\end{equation*}
The local matched precoders make the effective channel contributions positive semidefinite, so adding an RU cannot cancel the contributions already present in $\bfD_k(S)$. Under the stated precoding and per-node power policy, an additional RU with a nonzero access channel therefore strictly increases $A_k(S)$. The end-to-end benefit must still be weighed against the additional multicast decoding constraint in \eqref{eq:multicast}.

\subsubsection{End-to-End Rate} A cooperative message must traverse both transmission phases. Under decode-and-forward operation, the destination UE decodes the CJT signal without combining any BS signal received during fronthaul. The two portions of the payload interval support $\tau_kF(S)$ and $(1-\tau_k)A_k(S)$ bit/s/Hz, respectively. With no participating RU, the BS serves UE $k$ directly throughout $T_k$ at RF power $P_0$, yielding $R_{0k}=A_k(\varnothing)$. The delivered spectral efficiency is
\begin{equation}
R_k(S;\tau_k)=
\begin{cases}
R_{0k},&S=\varnothing,\\
\min\{\tau_kF(S),(1-\tau_k)A_k(S)\},&S\ne\varnothing.
\end{cases}
\label{eq:e2e}
\end{equation}
For a nonempty group, the slower phase limits the information delivered within $T_k$. Equation~\eqref{eq:e2e} gives the achievable spectral efficiency of the specified scheduled protocol, evaluated against direct BS transmission with the same payload airtime and BS power.

\subsection{Costs and Utilities}
Each participating RU supplies radio resources belonging to its owner. Receiving the fronthaul message, transmitting during CJT, and carrying out the required control procedures consume incremental device energy \cite{Jayaweera2024}. Serving a UE may also prevent the owner from using the device for other purposes. These costs affect whether an RU owner is willing to participate \cite{Yao2018}.

Let $\Delta P_i^{\mathrm{rx}}$ be the additional direct-current (DC) power of RU $i$ while receiving the fronthaul payload, and $\Delta P_i^{\mathrm{tx}}$ its additional DC power while jointly transmitting. One hardware model is $\Delta P_i^{\mathrm{tx}}=P_i^{\mathrm{cir}}+P_i/\eta_i^{\mathrm{PA}}$ \cite{Ngo2018Energy}, where $P_i^{\mathrm{cir}}$ is the incremental circuit power and $\eta_i^{\mathrm{PA}}\in(0,1]$ is the power-amplifier efficiency. The energy consumed by RU $i$ when assisting UE $k$ is
\begin{align*}
e_{ik}(\tau_k)={}&T_k\big[\tau_k\Delta P_i^{\mathrm{rx}}
+(1-\tau_k)\Delta P_i^{\mathrm{tx}}\big]
+e_{ik}^{\mathrm{ctrl}}.
\end{align*}
Here $e_{ik}^{\mathrm{ctrl}}$ includes the incremental energy for CSI acquisition, synchronization maintenance, and service control associated with an executed task. It excludes the receive and transmit energy already counted over $T_k$. Energy is measured relative to the device's operation without the task, and common activation overhead is assumed negligible.

Each owner has an incremental energy budget $Q_i$, so its feasible task choices are
\begin{equation*}
\calA_i(\bftau)=\left\{a_i\subseteq\calK:
\sum_{k\in a_i}e_{ik}(\tau_k)\le Q_i\right\}.
\end{equation*}
In particular, $\varnothing\in\calA_i(\bftau)$, and the feasible profile space is $\calA(\bftau)=\prod_{i\in\calM}\calA_i(\bftau)$.

The total owner cost of serving UE $k$ accounts for energy use and the opportunity cost of device occupation:
\begin{equation*}
c_{ik}(\tau_k)=\lambda_i e_{ik}(\tau_k)+o_{ik},
\end{equation*}
where $\lambda_i>0$ is the value assigned to one joule, $o_{ik}\ge0$ is additional opportunity cost not included in the energy term, and we assume $c_{ik}(\tau_k)>0$. For task set $a_i$, write $C_i(a_i;\bftau)=\sum_{k\in a_i}c_{ik}(\tau_k)$, with $C_i(\varnothing;\bftau)=0$, and $C(\bfa;\bftau)=\sum_iC_i(a_i;\bftau)$.

RU owners bear the participation costs, whereas the network gains when cooperation improves the delivered communication service. For each UE $k$, the difference $R_k(S_k(\bfa);\tau_k)-R_{0k}$ measures its end-to-end rate change relative to direct BS transmission, in bit/s/Hz. This physical rate gain can be negative if the fronthaul burden outweighs the coherent access gain. To express the rate changes in the same units as participation costs, let $w_k>0$ convert UE $k$'s delivered spectral efficiency into service value over its payload interval. For a constant value per delivered bit, $w_k$ equals that value multiplied by $B_{\mathrm{ch}}T_k$. The resulting incremental service value is
\begin{equation*}
V(\bfa;\bftau)=\sum_{k\in\calK}w_k
\big[R_k(S_k(\bfa);\tau_k)-R_{0k}\big].
\end{equation*}
The weighted sum $V$ measures the network-wide gain in communication service before any participation cost or payment. It is zero for the empty profile and can be negative for a nonempty profile. A positive total value does not require every UE to gain rate individually.

For an executed nonempty profile $\bfa\ne\bfa^{\varnothing}$, suppose each recruited owner receives a nonnegative transfer $p_i$ after verified service. Owner $i$ then earns $p_i-C_i(a_i;\bftau)$, while the operator retains the incremental service value after payments and its own execution overhead $h\ge0$, which includes BS energy and control costs. The operator payoff and the system-wide net surplus are
\begin{align*}
U_0&=V(\bfa;\bftau)-\sum_i p_i-h,\\
W(\bfa;\bftau)&=V(\bfa;\bftau)-C(\bfa;\bftau)-h.
\end{align*}
Here $U_0$ is the operator's return after paying the owners, whereas $W$ is the combined net gain of the operator and all participating owners. Payments redistribute this value but do not create it: for an executed nonempty profile, $W=U_0+\sum_i[p_i-C_i(a_i;\bftau)]$. Under direct BS transmission, no owners are recruited, no transfers or recruitment overhead are incurred, and $U_0=W(\bfa^{\varnothing};\bftau)=0$.

Payments must satisfy the budget $\sum_i p_i\le B$, with $B\ge0$, while the operator also requires $U_0\ge0$. All valuations, costs, and payments are expressed in common units of service value. For each recruitment protocol, $h$ is fixed across executed nonempty profiles and independent of $\bftau$, although different protocols may incur different overhead.

\begin{remark}[Service Value and Participation]
Since $W=V-C-h$ accounts for participation costs and implementation overhead, $V>0$ is necessary but not sufficient for $W>0$. Even when $W>0$, it measures the net value of a complete RU assignment, not the willingness of individual RU owners to participate under a given payment scheme. Individual participation decisions depend on the owners' compensation and participation costs, which are examined in Sec.~IV.
\end{remark}

\section{Cooperation Value}
Coherent transmission from additional RUs can strengthen the downlink to a UE, but their signals are useful only after the BS has distributed the common payload over wireless fronthaul. Each newly recruited RU brings another transmitter to coherent access and another receiver that the fronthaul multicast must serve. These effects work in opposite directions. An RU with a strong access channel may still reduce the information delivered within the UE's service interval if its fronthaul link slows down the first phase. The end-to-end rate gain from cooperation therefore cannot be inferred from the access gain or the number of participating RUs alone.

This tension raises a more fundamental question: how does the composition of an RU group determine its end-to-end rate gain? We first optimize the airtime split between fronthaul and coherent access to determine each candidate group's best achievable rate. We then examine group expansion both under separately optimized airtime and under a fixed operating schedule, before identifying gains that require several RUs to cooperate. These comparisons separate each RU group's communication value from owner participation costs.

\subsection{Time Allocation}
For a nonempty group $S$ with $F(S)>0$ and $A_k(S)>0$, allocating more time to fronthaul leaves less time for coherent access. The delivered rate is maximized when these two phase-limited rates are equal, yielding
\begin{equation}
\begin{aligned}
\tau_k^\star(S)&=\frac{A_k(S)}{F(S)+A_k(S)},\\
R_k^\star(S)&=\frac{F(S)A_k(S)}{F(S)+A_k(S)}.
\end{aligned}
\label{eq:optimal_time}
\end{equation}
In particular,
\begin{equation}
\frac{1}{R_k^\star(S)}=\frac{1}{F(S)}+\frac{1}{A_k(S)}.
\label{eq:reciprocal_time}
\end{equation}
The reciprocal of each phase rate gives the normalized airtime needed to carry a unit of information. These airtime requirements add because the same payload traverses both phases. A larger group can share the first-phase airtime while improving its second-phase rate, although a new multicast receiver may also lengthen the first phase. Optimizing the duration of successive transmission phases is also standard in half-duplex relay analysis \cite{Ng2011}. Define $R_k^\star(\varnothing)=R_{0k}$, which uses direct transmission without a fronthaul phase.

For a prescribed time fraction, cooperation improves direct BS service precisely when both transmission phases can support more than $R_{0k}$. This gives the physical cooperation window
\begin{equation}
\frac{R_{0k}}{F(S)}<\tau_k
<1-\frac{R_{0k}}{A_k(S)}.
\label{eq:physical_window}
\end{equation}
The interval is nonempty if and only if $R_k^\star(S)>R_{0k}$, as follows directly by intersecting the two phase-rate inequalities in \eqref{eq:e2e}. Its lower boundary is the fraction needed to distribute the common payload through fronthaul, while its upper boundary reserves sufficient time for coherent access. A strong distributed access channel translates into an end-to-end gain when fronthaul can deliver the common payload while leaving sufficient airtime for coherent access.

\subsection{RU Group Expansion}
Consider a nonempty group $S$ and a candidate RU $j\notin S$. Write $S'=S\cup\{j\}$. Under the coherent precoders in Sec.~II, $A_k(S')\ge A_k(S)$, whereas multicast reception constraints imply $F(S')\le F(S)$. An additional RU cannot weaken coherent access, but may slow down payload distribution.

An RU addition can be evaluated by comparing the best achievable rates of the two groups or by comparing their rates under the same operating time fraction. These two comparisons lead to distinct admission conditions.

\begin{proposition}[RU group expansion]\label{prop:ru_expansion}
Let $S\ne\varnothing$, $j\notin S$, and $S'=S\cup\{j\}$, with $F(S')>0$ and $A_k(S)>0$. When airtime is optimized separately for the two groups, adding RU $j$ strictly increases the delivered rate if and only if
\begin{equation}
\frac{1}{A_k(S)}-\frac{1}{A_k(S')}
>\frac{1}{F(S')}-\frac{1}{F(S)}.
\label{eq:optimal_admission}
\end{equation}
If RU $j$ has a nonzero access contribution and the announced fraction $\tau_k\in(0,1)$ is held fixed, it strictly increases the delivered rate if and only if
\begin{equation}
(1-\tau_k)A_k(S)<\tau_k F(S').
\label{eq:ru_admission}
\end{equation}
\end{proposition}

All proofs are provided in the supplementary material.

For separately optimized airtime, the left-hand side of \eqref{eq:optimal_admission} measures the access airtime saved per unit of information, while the right-hand side represents the extra fronthaul airtime imposed by the tighter multicast constraint. An additional RU improves the optimized rate precisely when the access saving outweighs the fronthaul cost. If it preserves $F(S)$ and strictly increases $A_k(S)$, admission is beneficial, whereas an RU with no access contribution cannot improve the rate. The first RU is instead compared with direct BS service, which requires no fronthaul phase: its optimized rate exceeds $R_{0k}$ exactly when the cooperation window \eqref{eq:physical_window} is nonempty. For an existing group, even a substantial coherent access gain may be outweighed by the new RU's multicast constraint. The benefit of array expansion therefore depends on the coherent access gain and the additional fronthaul burden imposed by the new RU.

The criterion in \eqref{eq:optimal_admission} compares the best achievable rates of two RU groups, each using its own optimal airtime split. It therefore characterizes the physical potential of group expansion. Under an announced operating schedule, however, the BS fixes $\tau_k$ before RU participation decisions, and the same fraction applies when a new RU joins. The fixed-schedule condition \eqref{eq:ru_admission} addresses this different comparison. At a fixed fraction, adding another multicast receiver cannot improve a fronthaul-limited group because its fronthaul rate cannot increase. If the original group is access-limited, the expanded group's fronthaul branch must still exceed the original delivered rate for the additional coherent contribution to improve it. This fixed-schedule test, rather than the separately optimized comparison, governs the rate change from unilateral RU participation.

\subsection{Collective Gains}
An owner considering participation individually may find no positive communication gain even if several RUs together improve the delivered rate. The relevant question is whether this effect persists when the time fraction is optimized separately for each candidate group.

For a single UE, suppress $k$ and assume $R_0>0$. For $F>R_0$, define the minimum access rate needed for a two-phase link to outperform direct BS service as
\begin{equation*}
\Theta(F)=\frac{R_0F}{F-R_0}.
\end{equation*}
A weaker fronthaul link raises this access-rate requirement, even when coherent access is unchanged. A group $S$ with $|S|\ge2$ is called a \emph{minimal useful group} if
\begin{equation}
R^\star(S)>R_0,\qquad
R^\star(T)\le R_0\quad\forall\,T\subsetneq S.
\label{eq:minimal_useful}
\end{equation}
Thus, every proper subgroup, including direct service with $T=\varnothing$, fails to produce a positive gain even when its airtime split is individually optimized.

\begin{theorem}[Collective-only cooperation]\label{thm:collective}
Let $S$ contain $m\ge2$ RUs, with $F(S),A(S)>0$. Then $S$ is a minimal useful group if and only if
\begin{subequations}
\begin{align}
F(S)&>R_0,\label{eq:collect_fh}\\
A(S)&>\Theta(F(S)),\label{eq:collect_group}\\
A(T)&\le\Theta(F(T)),\quad\forall\,\varnothing\ne T\subsetneq S.\label{eq:collect_subgroups}
\end{align}
\end{subequations}
Moreover, suppose all nonempty subgroups have a common fronthaul rate $F$ and aligned single-stream access rate $A(T)=\log_2[1+(a+\sum_{i\in T}b_i)^2]$, where $a>0$, $b_i>0$, and $R_0=\log_2(1+a^2)$. Let $A_{\mathrm{sub}}(S)=\max_{\varnothing\ne T\subsetneq S}A(T)$ denote the strongest proper-subgroup access rate. Then $A(S)>A_{\mathrm{sub}}(S)>R_0$, and $S$ is minimal useful precisely when
\begin{equation}
\frac{R_0A(S)}{A(S)-R_0}<F\le\frac{R_0A_{\mathrm{sub}}(S)}{A_{\mathrm{sub}}(S)-R_0}.
\label{eq:collective_interval}
\end{equation}
The interval is nonempty for every $m\ge2$.
\end{theorem}

The interval \eqref{eq:collective_interval} identifies an intermediate fronthaul regime: weaker fronthaul prevents even the complete group from improving direct service, whereas sufficiently strong fronthaul makes a smaller group useful. Under the common-fronthaul model, all members receive the same payload through a shared multicast phase. Adding an RU then raises the coherent access contribution without tightening the fronthaul bottleneck, so the complete array can cross a rate threshold that all smaller arrays miss.

The threshold also has a simple group structure. Write $b_{\min}=\min_{i\in S}b_i$. Since every $b_i>0$, the proper subgroup with the largest access rate is obtained by removing an RU with the smallest coherent amplitude:
\begin{equation*}
A_{\mathrm{sub}}(S)=\log_2\!\left[1+\left(a+\sum_{i\in S}b_i-b_{\min}\right)^2\right].
\end{equation*}
The fronthaul interval narrows as the complete group's access advantage over this strongest proper subgroup decreases. As $b_{\min}$ tends to zero with the other amplitudes fixed, the interval shrinks to zero, as shown in the proof. Thus, even the weakest access contributor can be essential to a minimal useful group: its removal leaves the strongest proper subgroup below the cooperation threshold. In heterogeneous networks, each subgroup has its own multicast bottleneck, and the general conditions \eqref{eq:collect_fh}--\eqref{eq:collect_subgroups} apply without a common-fronthaul assumption.

Minimal useful groups further reveal non-submodularity of the optimized cooperation value. Define $v(T)=R^\star(T)-R_0$ for $T\subseteq S$, so $v(\varnothing)=0$. For any partition $S=S_1\mathbin{\dot\cup}S_2$ into two nonempty subgroups, minimal usefulness gives
\begin{equation*}
v(S_1)+v(S_2)\le0<v(S)+v(\varnothing).
\end{equation*}
Submodularity would require $v(S_1)+v(S_2)\ge v(S)+v(\varnothing)$, whereas the above inequality shows the opposite. Thus, two RU subgroups that individually fail to improve direct service can generate positive cooperation value when combined, revealing group-level complementarity.

\begin{remark}[Fronthaul-induced complementarity]
The source of this complementarity is the rate loss incurred when cooperation introduces a fronthaul phase. To isolate this loss, consider the aligned single-stream, common-fronthaul model of Theorem~\ref{thm:collective}. Define $g_F(x)=F\log_2(1+x^2)/[F+\log_2(1+x^2)]$, retaining $a$, $b_i$, and $R_0$ as defined above. For nonempty $T\subseteq S$,
\begin{equation}
\begin{aligned}
v(T)&=g_F\!\left(a+\sum_{i\in T}b_i\right)-R_0\\
&=\left[g_F\!\left(a+\sum_{i\in T}b_i\right)-g_F(a)\right]
-\frac{R_0^2}{F+R_0}.
\end{aligned}
\label{eq:activation_decomposition}
\end{equation}
The bracketed term is the rate gained from the RUs' coherent access contributions relative to a two-phase link without those contributions. The final term captures the activation loss incurred when switching from direct service to two-phase cooperation. Under common fronthaul, this loss is identical for every nonempty RU group rather than accumulating with group size, while the coherent contributions of its members continue to add. For $a\ge1$, the function $x\mapsto\log_2(1+x^2)$ is increasing and concave over the relevant amplitude range, as is $y\mapsto Fy/(F+y)$ for $y\ge0$. Their composition $g_F$ is therefore increasing and concave. Thus, the rate increments from adding RUs to nonempty groups diminish, yet the complete group can overcome the initial fronthaul loss when none of its proper subgroups can. Under these conditions, the complementarity arises at the transition from direct service to two-phase cooperation, not from increasing marginal access gains.
\end{remark}

The activation penalty also determines how many individually weak RUs are needed before cooperation becomes beneficial. For $m$ identical RUs of amplitude $b>0$, the smallest group with a strictly positive gain is, when $F>R_0$,
\begin{equation}
 m_{\min}=\max\!\left\{1,\left\lfloor\frac{\sqrt{2^{\Theta(F)}-1}-a}{b}\right\rfloor+1\right\}.
\label{eq:min_useful_size}
\end{equation}
If $F\le R_0$, no finite group exceeds direct service under this common-fronthaul model. Equation~\eqref{eq:min_useful_size} follows by solving $\log_2[1+(a+mb)^2]>\Theta(F)$ for the smallest positive integer $m$. It quantifies how multicast quality and individual coherent contributions jointly determine the number of RUs needed to initiate useful cooperation. For heterogeneous RUs, the same cooperation tradeoff remains, but group-specific fronthaul and access rates must be evaluated using \eqref{eq:optimal_time}. In particular, the diminishing returns in the shared-fronthaul example need not persist when the multicast bottleneck changes with the participating group.

Consequently, a physically valuable cooperating group may have no useful standalone member, even when each RU contributes positively to coherent access. The admission criterion \eqref{eq:optimal_admission} also shows how adding an RU can reduce the end-to-end rate despite improving coherent access. These group-dependent gains matter when individual RU owners decide whether to participate.

\section{Noncooperative Participation}
Sec.~III shows that the value of MD-MIMO cooperation can depend on the joint participation of multiple RUs. When these RUs belong to independent owners, a beneficial group cannot be activated solely by the BS. Each owner decides which UE tasks to support by weighing the offered compensation against its participation cost. An RU may be unattractive in an incomplete group even though its contribution is valuable to the completed array.

We study these decisions as a noncooperative game under a publicly announced marginal-contribution tariff. The game characterizes stable participation profiles, but a valuable RU group may be stable once formed yet fail to emerge through unilateral entry. We therefore examine both this formation barrier and the payments required to sustain cooperation.

\subsection{Game Formulation}
The BS announces a common payment coefficient (tariff) $\eta\ge0$ and a fronthaul schedule $\bftau$ before owners respond. The schedule may be optimized before announcement but remains fixed during their decisions. We henceforth suppress $\bftau$ in the service value and owner costs when the schedule is fixed, and write $\bfa_{-i}$ for the actions of owners other than $i$.

\begin{definition}[Marginal-Contribution Participation Game]\label{def:participation_game}
For a given tariff $\eta$ and schedule $\bftau$, voluntary RU participation is modeled as the finite noncooperative game
\begin{equation*}
\mathcal G(\eta,\bftau)=\big(\calM,\{\calA_i(\bftau)\}_{i\in\calM},\{u_i\}_{i\in\calM}\big).
\end{equation*}
Each player is an RU owner $i\in\calM$, who chooses a feasible task set $a_i\in\calA_i(\bftau)$ at cost $C_i(a_i)$. Its marginal contribution is the service value lost when all its tasks are withdrawn,
\begin{equation*}
m_i(\bfa)=V(\bfa)-V(\varnothing,\bfa_{-i}).
\end{equation*}
The resulting owner utility is
\begin{equation}
u_i(\bfa;\eta)=\eta[m_i(\bfa)]^+-C_i(a_i).
\label{eq:posted_utility}
\end{equation}
Here $p_i(\bfa;\eta)=\eta[m_i(\bfa)]^+$ denotes the payment to owner $i$, with $[x]^+=\max\{x,0\}$. Thus, negative marginal contributions receive no reward, and inactive owners receive no payment. Given the other owners' actions $\bfa_{-i}$, owner $i$ solves
\begin{equation*}
\max_{a_i\in\calA_i(\bftau)}u_i(a_i,\bfa_{-i};\eta).
\end{equation*}
A feasible profile is a pure-strategy Nash equilibrium if no owner can increase its utility by unilaterally replacing its task set with another feasible one.
\end{definition}

We next examine whether independent owner decisions settle at equilibrium. Although the posted payment rule clips negative marginal contributions, best responses admit an exact-potential representation \cite{Monderer1996}.

\begin{lemma}[Potential representation]\label{lem:potential}
The best responses to \eqref{eq:posted_utility} coincide with those of the signed utility $\widetilde u_i(\bfa)=\eta m_i(\bfa)-C_i(a_i)$. The signed game has exact potential
\begin{equation}
\Phi_\eta(\bfa)=\eta V(\bfa)-\sum_iC_i(a_i).
\label{eq:potential}
\end{equation}
Consequently, the posted game has a pure-strategy Nash equilibrium, and every maximal sequence of strict best-response updates in its finite action space terminates at an equilibrium.
\end{lemma}

By Lemma~\ref{lem:potential}, the pure-strategy Nash equilibrium condition in Definition~\ref{def:participation_game} is equivalent to
\begin{equation}
\eta\big[V(\bfa)-V(a_i',\bfa_{-i})\big]\ge C_i(a_i)-C_i(a_i')
\label{eq:ne_condition}
\end{equation}
for every owner $i$ and feasible alternative $a_i'\in\calA_i(\bftau)$. Each inequality is linear in $\eta$, so the tariffs supporting a prescribed profile form an interval, possibly empty. In particular, an active owner must obtain enough value to justify removing any individual task.

When the energy budgets allow every task subset, the best response can be determined separately for each UE. For fixed opponents' actions, let $S_{-i,k}=\{j\ne i:k\in a_j\}$ and define
\begin{equation*}
\Delta V_{ik}=V_k(S_{-i,k}\cup\{i\};\tau_k)
-V_k(S_{-i,k};\tau_k),
\end{equation*}
where $V_k(S;\tau_k)=w_k[R_k(S;\tau_k)-R_{0k}]$. The signed payoff of owner $i$ is then the sum of $\eta\Delta V_{ik}-c_{ik}(\tau_k)$ over its selected tasks. Thus owner $i$ includes task $k$ when $\eta\Delta V_{ik}>c_{ik}(\tau_k)$, excludes it when the inequality is reversed, and is indifferent at equality. A binding shared energy budget couples these otherwise separable task decisions.

The potential establishes equilibrium existence and finite convergence of strict best responses, while the equilibrium reached from direct BS service depends on the response path. Operator profitability further depends on the payments and execution overhead: at $\eta=1$, the potential equals $V-C$, exceeding the system-wide net surplus $W$ by $h$ for an executed nonempty profile. We examine formation and payment feasibility in turn.

\subsection{Formation Gap}
Theorem~\ref{thm:collective} identifies gains that require joint participation, whereas a unilateral entrant evaluates the group before it is complete. We formalize the resulting formation barrier.

\begin{definition}[Formation Gap]\label{def:formation_gap}
For a fixed announced schedule and public tariff, a nonempty pure-strategy Nash equilibrium profile $\bfa^\star$ exhibits a formation gap under unilateral best-response dynamics if no sequence of strictly improving updates leads from the empty profile $\bfa^{\varnothing}$ to $\bfa^\star$.
\end{definition}

An owner's first entry depends on its standalone contribution, not the value of the completed group. For a fixed announced schedule, define $g_{ik}=w_k[R_k(\{i\};\tau_k)-R_{0k}]$. Since value and cost are additive across tasks at empty participation, an initial profitable entry exists exactly when some energy-feasible task satisfies $\eta g_{ik}>c_{ik}$. The definition allows a particular nonempty equilibrium to be unreachable even if another nonempty profile can be reached. A minimal useful group presents a stronger obstruction: no member can profitably enter alone, although the complete group can have positive value.

We now consider the formation of an arbitrary minimal useful group $S$ as defined in \eqref{eq:minimal_useful}. Restrict the candidate owners to $S$ for a single UE, with $|S|\ge2$. Its positive gain requires all members to participate. Every proper subgroup fails even with its own optimal airtime split, so an announced fraction cannot make an isolated entrant useful. With strictly positive participation costs, the initial-entry barrier persists for any nonnegative public payment coefficient.

Choose any announced fraction $\tau^\dagger$ in the nonempty cooperation window \eqref{eq:physical_window} of $S$ that satisfies the owners' energy budgets, and keep it fixed throughout unilateral responses. The group-specific optimum $\tau^\star(S)$ is one such choice when energy-feasible, but is not required. For every $T\subseteq S$, define its value at the announced fraction by
\begin{equation*}
g(T)=w[R(T;\tau^\dagger)-R_0],\qquad
G=g(S)>0,
\end{equation*}
so $g(\varnothing)=0$ and $g(T)\le0$ for all proper subsets. For each owner $i\in S$, denote its full-group removal contribution and strictly positive service cost by
\begin{equation*}
d_i=G-g(S\setminus\{i\}),\qquad
c_i=C_i(\{k\};\tau^\dagger)>0.
\end{equation*}

\begin{theorem}[Formation barrier for minimal useful groups]\label{thm:formation}
Consider the single-UE public marginal-contribution game restricted to a minimal useful group $S$, with any fixed fraction $\tau^\dagger$ in its physical cooperation window for which every owner's task is energy-feasible. For every $\eta\ge0$, the empty profile is a strict Nash equilibrium, and no sequence of strictly improving unilateral entries can start from it. Every full-group removal contribution satisfies
\begin{equation}
 d_i\ge G>0,\qquad
 \sum_{i\in S}d_i\ge |S|G.
 \label{eq:collective_marginal}
\end{equation}
The complete group $S$ is also a Nash equilibrium if and only if
\begin{equation}
 \eta\ge\eta_{\min}\triangleq
 \max_{i\in S}\frac{c_i}{d_i}>0.
 \label{eq:general_stable_tariff}
\end{equation}
Hence, whenever the complete group is stable, it exhibits a formation gap despite its positive physical value.
\end{theorem}

\begin{figure}[!t]
\centering
\includegraphics[width=0.95\columnwidth,trim=0pt 1.5pt 0pt 1.5pt,clip]{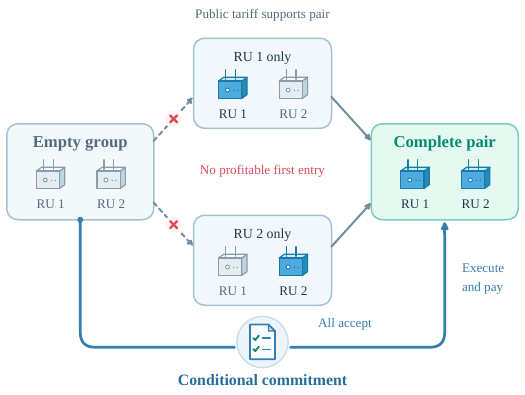}
\caption{Formation gap in two-RU participation. The empty group and complete pair can both be Nash equilibria under public marginal-contribution payments, while conditional commitment enables recruitment of the complete group.}
\label{fig:formation_gap}
\end{figure}

The inequality \eqref{eq:collective_marginal} has a direct payment interpretation. Each $d_i$ measures what would be lost by removing \emph{that} owner from an otherwise complete array. These counterfactual losses overlap: their sum can exceed the entire incremental service value $G$, and the factor can be at least $|S|$ for a minimal useful group. Payments at the full profile are $\eta d_i$, not a division of $G$ into disjoint shares. A large removal contribution can therefore make continued participation attractive while simultaneously making a common tariff expensive.

Fig.~\ref{fig:formation_gap} illustrates the two-RU case, for which $S=\{1,2\}$, $g_i=g(\{i\})\le0$, and $d_i=G-g(S\setminus\{i\})$. It shows why raising the public coefficient alone cannot initiate a group whose singleton contributions are nonpositive. Once both RUs are present, their positive removal contributions may sustain the pair. Theorem~\ref{thm:formation} establishes the same distinction for any minimal useful group in the specified single-UE game. In a larger candidate pool, outsider deviations must also be checked to establish full-network equilibrium. The strict entry barrier established above applies to the game restricted to the minimal useful group.

\subsection{Payment Feasibility}
A public tariff is announced before the participants are known, and its payment rule must be affordable for every feasible response profile, including those not reached by a particular best-response order. For the fixed announced schedule, let
\begin{equation*}
D(\bfa)=\sum_i[m_i(\bfa)]^+,\qquad
D_{\max}=\max_{\bfa\in\calA(\bftau)}D(\bfa).
\end{equation*}
The tariff is credible under the budget $B$ if and only if
\begin{equation}
\eta D_{\max}\le B.
\label{eq:cash_all}
\end{equation}
This all-profile budget guarantee is separate from the owners' Nash conditions \eqref{eq:ne_condition}. At an executed nonempty profile, the operator must also cover the payments and execution overhead from the incremental service value.

Theorem~\ref{thm:formation} identifies the smallest tariff that keeps a minimal useful group intact. Raising the tariff enough to retain its members, however, also raises the operator's payment liability, whose maximum need not occur at the complete group. In the single-UE game restricted to $S$, define
\begin{equation*}
\begin{aligned}
D_S&=\sum_{i\in S}d_i,\\
D_{\max,S}&=\max_{T\subseteq S}\sum_{i\in T}
\big[g(T)-g(T\setminus\{i\})\big]^+.
\end{aligned}
\end{equation*}
Here $D_{\max,S}\ge D_S>0$. Since the actual full-group payment is $\eta D_S$, a common tariff stabilizes $S$, is credible under the budget for every possible subset, and leaves the operator nonnegative utility at $S$ if and only if
\begin{equation}
\eta_{\min}\le\eta\le
\min\!\left\{\frac{B}{D_{\max,S}},\frac{G-h}{D_S}\right\}.
\label{eq:general_price_interval}
\end{equation}
This follows by intersecting \eqref{eq:general_stable_tariff}, the all-profile cash restriction \eqref{eq:cash_all}, and $G-h-\eta D_S\ge0$. It is a supportability condition for the complete group, not a guarantee that independent entries will reach it. In particular, a group may be physically useful but too expensive to support at any public tariff, or it may be supportable yet remain inaccessible from empty participation.

Even though every proper subgroup has nonpositive net service gain, removing an owner from a proper subgroup may still reduce its value. Such a subgroup can therefore generate positive removal-based payments. For this reason $D_{\max,S}$ cannot generally be replaced by $D_S$: the full-profile payment alone does not certify a public promise covering all feasible subsets.

The same general calculation explains the additional payment required by a common tariff. At its smallest stabilizing coefficient, the complete-group payment is
\begin{equation}
P_{\mathrm{pub}}^{\min}
=D_S\max_{i\in S}\frac{c_i}{d_i}
\ge\sum_{i\in S}c_i.
\label{eq:price_premium}
\end{equation}
Indeed, $d_i\eta_{\min}\ge c_i$ for every owner, with equality for all owners precisely when their cost-to-contribution ratios $c_i/d_i$ are identical. Individualized conditional transfers $c_i+\epsilon_i$ approach the aggregate cost as the strictly positive surpluses $\epsilon_i$ tend to zero. The common-coefficient payment premium and the formation gap are different obstacles: equal cost-to-contribution ratios remove the premium but do not make a loss-making first entry profitable. These obstacles motivate conditional commitments and owner-specific compensation.

\section{Coordinated Recruitment}
Sec.~IV established that autonomous entry can be blocked by group-dependent gains and that a common marginal-contribution tariff can make cooperation expensive. Conditional commitments address the entry barrier by linking participation to acceptance by the complete group, while individualized transfers address the payment premium.

The BS first evaluates candidate RU assignments and schedules, then offers the selected group a binding conditional agreement. Each owner commits to participate only if all required owners accept, so no one incurs the cost of an incomplete group. We study two coordinated mechanisms: common commitment with a uniform marginal-contribution coefficient, and individual commitment with cost-based payments. In either case, the complete offer must fit the payment and device energy budgets and leave nonnegative operator utility.

\subsection{Conditional Commitments}
A complete conditional offer specifies an RU assignment $\bfa\ne\bfa^{\varnothing}$, the fronthaul fractions $\bftau$ for its scheduled UE intervals, and an individualized transfer $q_i$ to each owner whose RU is required. Every invited owner observes the complete offer and decides in a publicly specified order. Acceptance is binding if all required owners subsequently accept. A rejection terminates the invitation sequence, releases earlier commitments, and returns service to direct BS transmission. Service costs and transfers occur only after every owner accepts and the agreed service is executed. The BS commits to activate and pay an accepted agreement.

For a profile with known owner costs, each participating owner obtains $q_i-C_i(a_i;\bftau)$ upon execution and zero if the proposal fails. The operator's payment budget and incremental service value determine how much it can promise. The following result relates the economic feasibility of the complete group to its implementation through sequential commitments.

\begin{theorem}[Coordinated implementation]\label{thm:gap}
Let $\bfa\ne\bfa^{\varnothing}$ be a fixed RU assignment, with required owners $\calM_+(\bfa)=\{i:a_i\ne\varnothing\}$, and let the proposed fractions satisfy their energy budgets. Suppose owner costs and the offer are common knowledge, conditional commitments are enforceable, and an unexecuted acceptance incurs no owner cost. If $q_i>C_i(a_i;\bftau)$ for every required owner, full acceptance and execution is the unique subgame-perfect equilibrium outcome of the sequential protocol. Such strictly beneficial transfers can be funded within the budget $B$ while ensuring nonnegative operator utility if and only if
\begin{equation}
C(\bfa;\bftau)<\min\{B,V(\bfa;\bftau)-h\}.
\label{eq:general_implementation}
\end{equation}
This criterion applies to any finite number of required owners, including the minimal useful groups considered in Theorem~\ref{thm:formation}.
\end{theorem}

The result addresses the formation obstacle without changing the physical transmission scheme. The owner who commits early is not required to transmit unless the other required owners also accept. For a nonempty assignment, \eqref{eq:general_implementation} is equivalent to $W(\bfa;\bftau)>0$ and $C(\bfa;\bftau)<B$. Positive system-wide net surplus makes it possible to compensate owners and cover the operator's overhead, while the separate budget condition ensures that the transfers can be funded. The criterion is independent of the invitation order, although the order remains part of the executable protocol.

Individualized compensation also connects conditional recruitment to the public game's potential. Each active owner receives $q_i=C_i(a_i;\bftau)+\epsilon$, so for an executed nonempty assignment the operator retains $U_{\rm ind}=W-\epsilon|\calM_+|$.

At $\eta=1$, $\Phi_1=V-C=W+h$ for executed nonempty assignments. Thus, with the active owner set fixed, individualized commitment, system-wide net surplus, and the potential rank executed assignments identically. This alignment does not ensure identical outcomes: unilateral public play may stop before a more valuable complete group forms, whereas conditional commitments coordinate acceptance. Public tariffs must also fund payments across all feasible response profiles, rather than only the selected assignment.

\subsection{Time and Energy Feasibility}
Theorem~\ref{thm:gap} determines whether a complete offer can be executed for a given assignment and time allocation. Choosing that allocation is a further step: the physical rate optimum in Sec.~III need not satisfy the owners' energy and payment budgets. Fronthaul reception and joint transmission consume different amounts of device energy, so the time split affects both delivered service and the cost of securing participation. We therefore identify the time fractions for which a candidate group is economically executable.

For one nonempty group $S$ serving UE $k$, denote the aggregate owner cost by
\begin{equation*}
C_S(\tau_k)=\sum_{i\in S}\big[\lambda_i e_{ik}(\tau_k)+o_{ik}\big].
\end{equation*}
This cost is affine in the time fraction under the energy model in Sec.~II. The corresponding system-wide net surplus is
\begin{equation*}
W_S(\tau_k)=w_k\big[R_k(S;\tau_k)-R_{0k}\big]-C_S(\tau_k)-h.
\end{equation*}
By Theorem~\ref{thm:gap}, a time fraction enables strictly beneficial affordable commitments when $W_S(\tau_k)>0$ and $C_S(\tau_k)<B$, provided the owners' energy budgets are met. The two transmission phases turn these conditions into an explicit interval.

\begin{proposition}[Economic cooperation window]\label{thm:tau}
For a prescribed $S$ and $\tau_k\in(0,1)$, strictly beneficial individualized transfers are possible within budget $B$ and with nonnegative operator utility if and only if
\begin{subequations}
\begin{align}
w_k\tau_k F(S)&>w_kR_{0k}+C_S(\tau_k)+h,
\label{eq:tau_F}\\
w_k(1-\tau_k)A_k(S)&>w_kR_{0k}+C_S(\tau_k)+h,
\label{eq:tau_A}\\
C_S(\tau_k)&<B.
\label{eq:tau_budget}
\end{align}
\end{subequations}
These strict inequalities define an open interval, possibly empty. Intersecting it with $e_{ik}(\tau_k)\le Q_i$ for all $i\in S$ gives the executable time fractions for the group.
\end{proposition}

The lower bound allocates enough fronthaul airtime to deliver the message and cover the participation costs, while the upper bound leaves enough time for coherent access to do the same. This economic interval is narrower than the physical cooperation window \eqref{eq:physical_window} and may be empty even when rate-improving cooperation is possible. In addition, the cash and energy constraints can exclude otherwise attractive fractions.

\begin{remark}[Rate and Surplus Alignment]
Although reception and transmission have different energy costs, the affine cost model gives a useful alignment between physical rate and net surplus. If owner costs are nonnegative over $[0,1]$ and $W_S(\tau_k)$ is positive for some $\tau_k\in(0,1)$, the physically optimal fraction $\tau_k^\star(S)$ also maximizes the system-wide net surplus in the absence of further resource restrictions. Indeed, $W_S$ is affine on either side of $\tau_k^\star(S)$ and nonpositive at both endpoints. Positive surplus therefore requires an increasing left branch and a decreasing right branch. A different time split becomes preferable for execution when energy or payment-budget limits exclude the physical optimum.
\end{remark}

When an owner assists several UEs, its total energy budget couples the separately scheduled UE intervals. Independent physical time optimization then need not produce an executable assignment. This coupling can be checked without introducing a nonlinear optimization over time fractions.

\begin{proposition}[Per-UE time feasibility]\label{prop:multi_tau}
For a fixed nonempty assignment $\bfa$, let $\calK_+=\{k:S_k(\bfa)\ne\varnothing\}$. There exist time fractions and strictly beneficial affordable offers if and only if there are $0<\tau_k<1$ and $t_k\ge0$, $k\in\calK_+$, satisfying
\begin{equation}
\label{eq:multi_feasibility}
\begin{aligned}
&t_k\le\tau_k F(S_k),\quad k\in\calK_+,\\
&t_k\le(1-\tau_k)A_k(S_k),\quad k\in\calK_+,\\[3pt]
&\sum_{k\in\calK_+}w_k(t_k-R_{0k})>C(\bfa;\bftau)+h,\\
&C(\bfa;\bftau)<B,\\
&\sum_{k\in a_i}e_{ik}(\tau_k)\le Q_i,\quad i\in\calM.
\end{aligned}
\end{equation}
For a fixed assignment, all constraints are affine. Strict feasibility holds if a linear program (LP) maximizing a common slack over scaled strict inequalities has a positive optimum.
\end{proposition}

Here $t_k$ is an auxiliary supported rate for UE $k$ that expresses the minimum of the two time-weighted phase rates through linear inequalities. Joint assignment selection remains combinatorial because the selected RU sets determine both $F(S_k)$ and $A_k(S_k)$.

\subsection{Recruitment Optimization}
The BS must choose not only which RU sets to recruit and how to allocate their fronthaul time, but also how to secure their participation. We compare three recruitment mechanisms under the same physical and owner constraints. Under a public tariff, owners respond independently to a posted marginal-contribution coefficient. Common commitment conditions execution on acceptance of the complete group but retains a uniform coefficient. Individual commitment uses the same group-level condition and pays each owner its cost plus a participation margin. In every case, the BS fixes the proposed assignment and time fractions before the owners make their participation decisions.

At a matched schedule and tariff, public play versus common commitment isolates the effect of conditional entry. For a fixed assignment and schedule, common versus individual commitment isolates the common-coefficient payment premium. Once assignments and schedules are reoptimized, the mechanisms can also choose different RU groups. The public tariff still faces the all-profile payment condition \eqref{eq:cash_all}.

\begin{algorithm}[!t]
\caption{Cooperation Realization}
\label{alg:recruit}
\begin{algorithmic}[1]
\Require $B$, $\epsilon>0$, channel and owner parameters, $\mathcal T$, $\mathcal E(\bftau)$, time-allocation mode
\State Precompute $F(S),A_k(S)$ and initialize $(U_j^\star,\mathcal O_j^\star)\gets(0,\bfa^\varnothing)$
\For{each $\bfa\ne\bfa^\varnothing$}
  \State $(\bftau,U)\gets$ solve \eqref{eq:individual_lp} or search $\mathcal T$
  \State $q_i\gets C_i(a_i;\bftau)+\epsilon$ and call $\mathsf{keep}_{\rm ind}(\bfa,\bftau,\mathbf q,U)$
  \For{$\bftau\in\mathcal T$}
    \State $m_i\gets V(\bfa)-V(\varnothing,\bfa_{-i})$ for $i\in\calM_+(\bfa)$
    \State \textbf{continue if} $\min_{i\in\calM_+}m_i\le0$
    \State $\eta_c\gets\max_{i\in\calM_+}\frac{C_i(a_i;\bftau)+\epsilon}{m_i}$ and $q_i\gets\eta_c m_i$
    \State $U\gets V(\bfa)-\sum_iq_i-h$ and call $\mathsf{keep}_{\rm com}(\bfa,\bftau,\mathbf q,U)$
  \EndFor
\EndFor
\For{$\bftau\in\mathcal T$}
  \State $D_{\max}\gets\max_{\bfa\in\calA(\bftau)}D(\bfa)$
  \For{$\eta\in\mathcal E(\bftau)$ with $\eta D_{\max}\le B$}
    \State $\bfa_\eta\gets\mathsf{BR}_{\rm cyc}(\bfa^\varnothing;\bftau,\eta)$
    \State $U\gets V(\bfa_\eta)-\eta D(\bfa_\eta)-h\mathbf{1}_{\{\bfa_\eta\ne\bfa^\varnothing\}}$
    \State $\mathsf{keep}_{\rm pub}(\bfa_\eta,\bftau,\eta,U)$
  \EndFor
\EndFor
\State \Return $\mathcal O_{\rm ind}^\star,\mathcal O_{\rm com}^\star,\mathcal O_{\rm pub}^\star$
\end{algorithmic}
\end{algorithm}

For a fixed nonempty assignment $\bfa$, individualized transfers use $q_i=C_i(a_i;\bftau)+\epsilon$ for each active owner. Its optimal operator utility is obtained from
\begin{equation}
\begin{aligned}
\max_{\bftau,\,\{t_k\}}\quad
&\sum_{k\in\calK_+}w_k(t_k-R_{0k})
-C(\bfa;\bftau)\\
&\quad-h-\epsilon|\calM_+(\bfa)|
\end{aligned}
\label{eq:individual_lp}
\end{equation}
subject to the two rate constraints for each active UE in \eqref{eq:multi_feasibility}, $0\le\tau_k\le1$, $t_k\ge0$, the shared owner energy budgets, and
\begin{equation*}
C(\bfa;\bftau)+\epsilon|\calM_+(\bfa)|\le B.
\end{equation*}
Every constraint and the objective are affine for a fixed assignment, so this is a linear program. Its closed time bounds permit endpoints during optimization. If an active UE task receives $\tau_k=0$ or $1$, that task delivers zero rate. In the full assignment search, serving that UE directly and removing its associated RU tasks avoids their participation costs and releases device resources. Therefore, an optimal positive-utility recruitment outcome can be selected with interior fractions for every active UE, even though a fixed-assignment LP may return an endpoint. At the optimum, the auxiliary rates $t_k$ attain the delivered rates. The LP uses a prescribed positive participation margin $\epsilon$. An assignment satisfying the strict-feasibility condition in \eqref{eq:general_implementation} need not remain feasible at a larger fixed margin, so $\epsilon$ is kept explicit when comparing executable offers.

\begin{table}[!t]
\caption{Parameters for the spatial network experiments}
\label{tab:numerical}
\centering
\footnotesize
\begingroup
\renewcommand{\arraystretch}{0.95}
\begin{tabular}{@{}p{0.50\columnwidth}p{0.44\columnwidth}@{}}
\toprule
Parameter & Value \\
\midrule
Carrier $f_c$ / bandwidth $B_{\mathrm{ch}}$ & $3.5$ GHz / $20$ MHz \\
BS/RU RF output power & $30/23$ dBm \\
Noise density / noise figure & $-174$ dBm/Hz / $7$ dB \\
UE interval / control energy & $10$ ms / $0.5$ mJ/task \\
Incremental RU Rx/Tx DC power & $0.4/1.2$ W \\
Service weight $w_k$ & $1$ SVU/(bit/s/Hz) \\
Energy valuation $\lambda_i$ & Uniform in $[2,6]$ SVU/J \\
Opportunity cost $o_{ik}$ & Uniform in $[0.005,0.025]$ SVU \\
Operator overhead $h$ & $0.04$ SVU/assignment \\
Participation margin $\epsilon$ & $10^{-5}$ SVU/active owner \\
Payment budget $B$ & $0$--$0.6$ SVU \\
Energy budget $Q_i$ & $30$ mJ (default) \\
\bottomrule
\end{tabular}
\endgroup
\end{table}

\begin{figure}[!t]
\centering
\includegraphics[width=0.8\columnwidth]{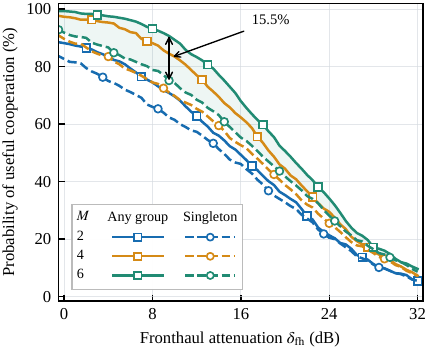}
\caption{Probability of improving direct service for nested RU pools ($K=2$). Solid: any nonempty group; dashed: one RU, with optimized airtime. Fronthaul loss $\delta_{\rm fh}$ scales BS--RU channel powers by $10^{-\delta_{\rm fh}/10}$, with access links fixed. Shading: probability of collective-only cooperation for $M=6$.}
\label{fig:collective_value}
\end{figure}

Enumerating assignments and solving the fixed-assignment LP gives the best individual commitment under the continuous-time model. Common commitment uses the minimum supporting tariff, whereas public tariffs additionally enforce all-profile affordability and follow strict best responses from direct service. Algorithm~\ref{alg:recruit} compares the mechanisms. Here $j\in\{\mathrm{ind},\mathrm{com},\mathrm{pub}\}$ indexes the three mechanisms, and $\mathcal O_j^\star$ denotes the best outcome found for mechanism $j$, initialized at direct BS service. The set $\mathcal T$ contains candidate schedules and $\mathcal E(\bftau)$ contains tariff switching points and interval representatives. The operation $\mathsf{keep}_j$ stores only feasible offers that improve $U_j^\star$, including their assignment, schedule, and payments. For public tariffs, the stored coefficient determines payments through \eqref{eq:posted_utility}. The operation $\mathsf{BR}_{\rm cyc}$ follows the announced cyclic strict best responses, retaining current actions on ties. Here $V$, $m_i$, and $D$ use the loop's fixed $\bftau$.

\par\noindent\textit{Complexity Analysis.}\enspace
With $M$ RUs and $K$ UEs, Algorithm~\ref{alg:recruit} enumerates $2^{MK}$ assignments. Let $T_{\mathrm{LP}}(M,K)$ denote the cost of the fixed-assignment LP, $N_\tau$ the number of candidate time vectors, and $N_\eta$ the maximum number of public-tariff candidates per schedule. With the rate tables and candidate sets given, the worst-case search complexity in the LP mode is $\mathcal O\big(2^{MK}[T_{\mathrm{LP}}(M,K)+N_\tau MK(1+N_\eta2^K)]\big)$. Thus the exhaustive search provides an optimization benchmark rather than a polynomial-time recruitment method. The derivation and the grid-search variant are given in the supplementary material.

\begin{figure}[!t]
\centering
\includegraphics[width=0.8\columnwidth]{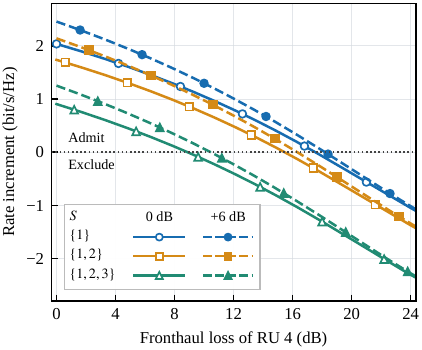}
\caption{Rate increment from admitting RU~4 with separately optimized airtime. The UE is at $(240,0,1.5)$~m; RU horizontal positions are $(60,-30)$, $(100,45)$, $(150,-15)$, and $(210,10)$~m. Solid/hollow: nominal RU~4 access power; dashed/filled: $6$~dB higher access power.}
\label{fig:ru_admission_numeric}
\end{figure}

\section{Numerical Results}
The experiments follow the path from physical cooperation gains to an executable distributed array. We first examine when multiple RUs create value that no RU can provide alone, then show how participation and payment constraints determine which of these groups can actually form.

The spatial network contains a two-antenna BS at $(0,0,10)$~m, single-antenna RUs, and $r=1$. RU and UE horizontal coordinates are drawn independently and uniformly from $[40,180]\times[-70,70]$~m and $[220,260]\times[-40,40]$~m, respectively, at height $1.5$~m. Path loss follows
\begin{equation*}
\mathrm{PL}(d)=20\log_{10}\!\left(\frac{4\pi f_cd_0}{c}\right)
+10\alpha\log_{10}\!\left(\frac{d}{d_0}\right),
\end{equation*}
where $d$ is the three-dimensional link distance, $c$ is the speed of light, $d_0=1$~m, and the path-loss exponents are $\alpha=2.4$ and $3.2$ for fronthaul and access, respectively. Fronthaul channels follow Rician fading with a $6$-dB specular-to-diffuse power ratio, and the BS uses a half-wavelength-spaced array along the $y$ axis. Access channels follow independent Rayleigh fading. Small-scale coefficients have unit power before path loss. For the rank-one, two-antenna setting, we solve the multicast precoder in \eqref{eq:multicast} by enumerating stationary points and intersections of equal-rate curves on the unit sphere.

Economic quantities are expressed in service-value units (SVU). Table~\ref{tab:numerical} summarizes the other parameters. With this valuation convention, $w_k=1$ corresponds to $5\times10^{-6}$ SVU per delivered bit. We use $300$ matched network realizations across mechanisms and budgets. For collective gains with two UEs per network, these yield $600$ UE observations. The $M=2$ and $4$ RU pools are nested within each six-RU realization. At $K=2$, the baseline $Q_i=30$~mJ exceeds the maximum $25$~mJ needed for both tasks, so shared-energy effects are isolated in Fig.~\ref{fig:shared_energy}.

We compare public tariffs, common commitment, and individual commitment as defined in Sec.~V. Public tariffs induce cyclic strict best responses from the empty profile and obey the all-profile budget constraint \eqref{eq:cash_all}. Both commitment mechanisms bind the full assignment, with payments $q_i=\eta[m_i]^+$ and $q_i=C_i+\epsilon$, respectively. All $2^{MK}$ assignments are examined, with direct BS service retained whenever recruitment does not increase operator utility. The spatial comparison uses a $0.0125$ time grid supplemented by seven quantiles of the group-optimal fractions, whereas the controlled single-UE comparison uses a $0.0001$ grid including both group-optimal fractions. The shared-energy experiment optimizes time continuously through \eqref{eq:individual_lp}. Shading in Figs.~\ref{fig:payment_budget} and~\ref{fig:shared_energy} denotes $95\%$ confidence intervals over network realizations.

\begin{figure}[!t]
\centering
\includegraphics[width=0.8\columnwidth]{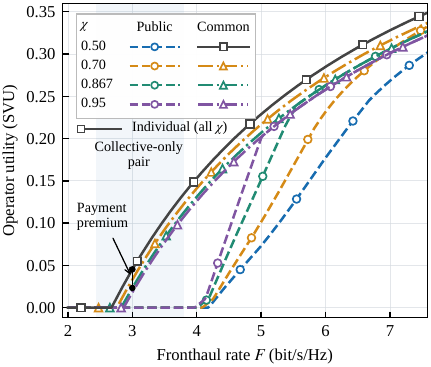}
\caption{Recruitment utility versus owner cost split $0.03(1-\chi,\chi)$ SVU. BS/RU amplitudes are $1/0.25$, multicast rate is $F$, and $B=0.1$, $h=0.01$ SVU. Each mechanism optimizes airtime. Black: individual commitment for all $\chi$ and common commitment at $\chi=0.5$. Shading: collective-only pair regime.}
\label{fig:formation_numeric}
\end{figure}

\subsection{Collective Gains and RU Admission}

The separation between the solid and dashed curves in Fig.~\ref{fig:collective_value} identifies \emph{collective-only cooperation}: some RU group improves direct service although no singleton does. At nominal fronthaul quality, increasing the RU pool from two to six raises the probability of a useful group from $88.2\%$ to $99.3\%$. With six RUs, the collective-only probability is $7.5\%$ ($45$ of the $600$ UE observations), including $16$ that require at least three RUs. The cases requiring at least three RUs illustrate the larger minimal useful groups characterized in Theorem~\ref{thm:collective}.

The collective-only probability peaks at $15.5\%$ around $9.5$~dB of additional fronthaul loss, before declining as multicast becomes too costly. Additional RUs can compensate for the shared fronthaul phase only while their access gain remains large enough. This intermediate regime reveals why the value of an RU group cannot be inferred from the usefulness of its members in isolation.

Fig.~\ref{fig:ru_admission_numeric} shows that the value of an additional RU also depends on the group it joins. At $12$~dB of RU~4 fronthaul loss, its admission improves groups $\{1\}$ and $\{1,2\}$ but reduces the rate of $\{1,2,3\}$. Even increasing RU~4's access power by $6$~dB shifts the latter admission threshold only from $8.9$ to $10.4$~dB. The larger array offers a stronger access link, yet every cooperating RU must still receive the payload over the common multicast phase. The sign change follows the group-expansion criterion \eqref{eq:optimal_admission}, making admission a property of the complete group rather than the candidate RU alone.

\subsection{Economic Barriers to Cooperation}

\begin{figure}[!t]
\centering
\includegraphics[width=0.8\columnwidth]{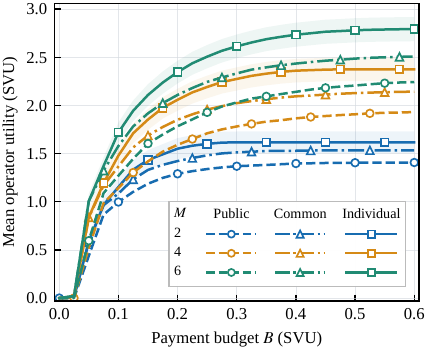}
\caption{Operator utility versus payment budget for three mechanisms and nested RU pools ($M=2,4,6$; $K=2$, $Q_i=30$~mJ). Colors: pool size; line styles: mechanism. Bands: $95\%$ confidence intervals for individual commitment.}
\label{fig:payment_budget}
\end{figure}

Fig.~\ref{fig:formation_numeric} exposes two distinct barriers between a rate-improving group and its realization. The two RUs contribute equal access amplitudes, while their total owner cost $C=0.03$ SVU is divided as $C(1-\chi,\chi)$. With identical receive and transmit DC powers, this cost does not depend on the announced time fraction. A pair can improve direct service for $F>2.428$ bit/s/Hz, but a singleton requires $F>3.797$ bit/s/Hz. At $F=3$ bit/s/Hz, the pair is profitable and can be sustained after formation, yet no RU can profitably enter first under any public tariff. Conditional commitment crosses this formation barrier: individual commitment achieves $0.0453$ SVU for every cost split, whereas common commitment falls to $0.0183$ SVU at $\chi=0.95$.

A common payment coefficient incurs an additional cost even with coordinated entry. For the considered $\chi\ge0.5$, equal removal contributions make the common offer pay $2\chi C+2\epsilon$, compared with $C+2\epsilon$ under individualized compensation. The premium $(2\chi-1)C$ in \eqref{eq:price_premium} grows with cost asymmetry without changing the group's physical value. Once a useful singleton exists, however, a cheaper owner can also initiate public cooperation: at $\chi=0.95$, the first positive public outcome occurs around $F=3.98$ rather than $4.20$ bit/s/Hz for balanced costs. Cost asymmetry can therefore hinder common pricing while facilitating sequential entry.

The formation barrier persists in the spatial experiments. Among these $45$ collective-only UE observations at nominal fronthaul quality, $24$ contain a minimal useful group affordable under individual commitment at $B=0.3$ SVU. In $17$ of these $45$ instances, a minimal useful group also meets the public supportability condition \eqref{eq:general_price_interval} in the single-UE game restricted to its members. A completed group can thus be financially supportable without being reachable from independent entry, as predicted by Theorem~\ref{thm:formation}.

\subsection{Cooperation Realization under Resource Constraints}

\begin{figure}[!t]
\centering
\includegraphics[width=0.8\columnwidth]{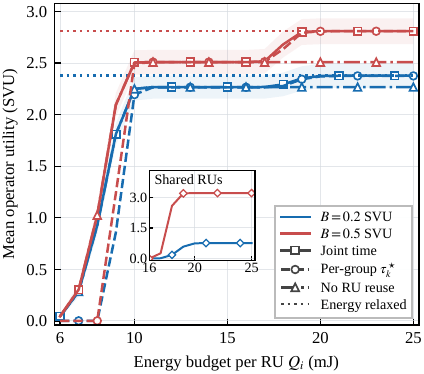}
\caption{Energy-constrained individual commitment ($M=6$, $K=2$). Joint time allocation, fixed rate-optimal airtime, and no-reuse baseline optimize admissible assignments. Dotted: energy limits relaxed. Inset: mean number of RUs serving both UEs under joint allocation.}
\label{fig:shared_energy}
\end{figure}

Fig.~\ref{fig:payment_budget} shows how payment constraints turn potential cooperation into an actual RU assignment. Larger RU pools provide more opportunities under all three mechanisms, but they also magnify their differences. At $B=0.3$ SVU, individual commitment improves operator utility over public tariffs by $28.7\%$ for $M=6$, compared with $18.1\%$ for $M=2$. With six RUs, the individualized mechanism recruits $4.22$ owners on average versus $2.41$ for public tariffs. The additional service value outweighs the increase in compensation, yielding a paired operator-utility gain of $0.583\pm0.026$ SVU at $95\%$ confidence.

More importantly, compensation changes the \emph{composition} of the cooperative array. At $M=6$ and $B=0.3$ SVU, individual commitment exceeds common commitment by $0.281$ SVU. In a sequential comparison that first changes payments, then reoptimizes airtime, and finally allows RU reassignment, the last stage accounts for $77.2\%$ of this improvement. The payment rule therefore changes which RU groups are economically worth recruiting.

The energy experiment in Fig.~\ref{fig:shared_energy} reveals a different constraint on realization. The rate-optimal time-allocation baseline fixes each group's airtime at its rate-optimal value, whereas joint time allocation adapts the two phases to the RUs' shared energy budgets. At $Q_i=8$~mJ, the rate-optimal time-allocation baseline selects direct service in every realization, but joint allocation achieves $1.026$ SVU at $B=0.5$ SVU. Because reception consumes less incremental DC power than transmission, a longer fronthaul phase can make an otherwise infeasible group executable despite reducing its physical rate, in line with Proposition~\ref{thm:tau}.

Energy also determines whether an RU can serve more than one UE. The joint and no-reuse schemes coincide before cross-UE reuse becomes feasible, then separate as $Q_i$ increases. At $B=0.5$ SVU and $Q_i=25$~mJ, permitting reuse increases operator utility from $2.510$ to $2.810$ SVU. A larger energy budget can even \emph{reduce} the number of recruited owners: at $B=0.2$ SVU, raising $Q_i$ from $12$ to $25$~mJ lowers the mean count from $3.66$ to $3.12$, while increasing utility from $2.268$ to $2.378$ SVU. Unlike the payment budget, which determines which offers can be afforded, the energy budget governs how a selected array can be shared across UE tasks.

\section{Conclusion}
In MD-MIMO, beneficial distributed arrays may remain unformed when RU participation is voluntary. We show that realizing wireless cooperation requires aligning radio-resource allocation with the incentives of independently owned RUs.

Our results establish a broader design principle: participation mechanisms shape the effective wireless topology. Conditional commitments overcome barriers to collective entry, while compensation and airtime determine which RU groups satisfy payment, profitability, and energy constraints. Individualized compensation improves operator utility largely by changing the recruited groups, not merely by reducing payments to a fixed group. The attainable benefits of distributed arrays thus depend jointly on wireless channels, resource allocation, and strategic participation. Future work can investigate repeated recruitment under mobility and channel aging, private owner costs, and imperfect CSI or synchronization.

\bibliographystyle{IEEEtran}
\bibliography{references}

\clearpage
\section*{Supplementary Material}

\begin{proof}[Proof of Proposition~\ref{prop:ru_expansion}]
The optimized rates are positive, so $R_k^\star(S')>R_k^\star(S)$ is equivalent to $1/R_k^\star(S')<1/R_k^\star(S)$. Substituting \eqref{eq:reciprocal_time} and rearranging gives \eqref{eq:optimal_admission}.

For fixed $\tau_k$, set $f=\tau_kF(S)$, $f'=\tau_kF(S')$, $a=(1-\tau_k)A_k(S)$, and $a'=(1-\tau_k)A_k(S')$. We have $f'\le f$ and, for a nonzero access contribution, $a'>a$. Consequently $\min\{f',a'\}>\min\{f,a\}$ holds exactly when $a<f'$, which is \eqref{eq:ru_admission}.
\end{proof}

\begin{proof}[Proof of Theorem~\ref{thm:collective}]
For $F,A>0$, the inequality $FA/(F+A)>R_0$ is equivalent to $F>R_0$ and $A>\Theta(F)$. Since multicast rates cannot increase when a receiver is added, $F(T)\ge F(S)>R_0$ for each nonempty $T\subsetneq S$. Applying the same rate test to the complete group and to every proper subgroup proves the first statement.

For the common-fronthaul model, every positive aligned RU contribution strictly increases the access rate. Consequently $A(S)>A_{\mathrm{sub}}(S)>R_0$. For $A>R_0$, the inequality $FA/(F+A)>R_0$ is equivalently $F>R_0A/(A-R_0)$. This fronthaul threshold is strictly decreasing in $A$. The complete group is useful when $F$ exceeds its threshold, while every proper subgroup remains ineffective when $F$ does not exceed the threshold associated with $A_{\mathrm{sub}}(S)$. This gives \eqref{eq:collective_interval}. Its strict lower bound is below its upper bound, so an $m$-RU minimal useful group exists for any $m\ge2$.

All $b_i$ are positive, so the largest proper-subgroup access rate is attained by removing an RU of smallest amplitude $b_{\min}=\min_{i\in S}b_i$. Subtracting the lower fronthaul bound in \eqref{eq:collective_interval} from the upper bound gives
\begin{equation*}
\Delta F=\frac{R_0^2\,[A(S)-A_{\mathrm{sub}}(S)]}{[A(S)-R_0][A_{\mathrm{sub}}(S)-R_0]}>0.
\end{equation*}
With all other amplitudes fixed, $b_{\min}\to0$ makes $A(S)-A_{\mathrm{sub}}(S)\to0$, while the denominators remain positive. Hence the interval width tends to zero.
\end{proof}

\begin{proof}[Proof of Lemma~\ref{lem:potential}]
When $m_i(\bfa)<0$ for an active action, the clipped and signed payoffs are both negative because the service cost is strictly positive. Inactivity gives zero. When $m_i(\bfa)\ge0$, the payoffs coincide. Thus both games have the same best responses. If only owner $i$ changes its task set, the resulting change in signed utility equals $\eta$ times the change in $V$ minus the change in $C_i$, which is the change in \eqref{eq:potential}. This gives the exact potential property \cite{Monderer1996}. A potential maximizer is a Nash equilibrium, and a strict best response strictly increases the potential.
\end{proof}

\begin{proof}[Proof of Theorem~\ref{thm:formation}]
The physical cooperation window ensures $G>0$. For every proper subset $T$, the definition of the optimized rate gives $R(T;\tau^\dagger)\le R^\star(T)\le R_0$, and hence $g(T)\le0$. At empty participation, owner $i$ would receive $\eta[g(\{i\})]^+-c_i=-c_i<0$ upon entry, whereas remaining inactive gives zero. Thus the empty profile is strict Nash, and no first strictly improving unilateral entry exists.

At the complete group, the lost service value when owner $i$ withdraws is $d_i=G-g(S\setminus\{i\})\ge G$. Its payoff from staying is therefore $\eta d_i-c_i$, whereas withdrawal yields zero. Since each owner has only the single UE task, the complete group is Nash exactly when $\eta d_i\ge c_i$ for every $i\in S$, which is \eqref{eq:general_stable_tariff}. Summing the bounds on $d_i$ proves \eqref{eq:collective_marginal}. As the empty profile has no improving first step, a stable complete group cannot be reached from it by strict unilateral improvement.
\end{proof}

\begin{proof}[Proof of Theorem~\ref{thm:gap}]
If all preceding owners have accepted, the last invited owner strictly prefers accepting, since successful execution yields $q_i-C_i>0$ and rejection yields zero. Its acceptance is therefore certain in this subgame. The preceding owner anticipates this response and likewise strictly prefers accepting. Backward induction gives full acceptance as the unique subgame-perfect outcome from the initial invitation, for any finite invitation order. To make all required owners strictly better off, total transfers must exceed $C(\bfa;\bftau)$. Budget feasibility and nonnegative operator utility bound those transfers above by $B$ and $V(\bfa;\bftau)-h$, respectively. They can all be met if and only if \eqref{eq:general_implementation} holds: choose $q_i=C_i+\epsilon_i$ with $\epsilon_i>0$ and a sufficiently small total margin.
\end{proof}

\begin{proof}[Proof of Proposition~\ref{thm:tau}]
By \eqref{eq:e2e}, the service gain in Theorem~\ref{thm:gap} is determined by the smaller of the fronthaul and access contributions. Both contributions must therefore exceed the direct transmission value plus owner cost and operator overhead. This gives \eqref{eq:tau_F} and \eqref{eq:tau_A}. Equation~\eqref{eq:tau_budget} supplies the cash requirement. Since $e_{ik}(\tau_k)$ is affine, each strict inequality defines a half-line in $\tau_k$. Their intersection with $(0,1)$ is an open interval, before imposing the weak energy restrictions.
\end{proof}

\begin{proof}[Proof of Proposition~\ref{prop:multi_tau}]
For any executable time vector, set $t_k=R_k(S_k;\tau_k)$. The first two constraints follow from \eqref{eq:e2e}, while the remaining constraints implement \eqref{eq:general_implementation} and the owner energy budgets. Conversely, the first two inequalities ensure $t_k\le R_k(S_k;\tau_k)$. Replacing $t_k$ by the actual delivered rate cannot decrease the incremental service value, since $w_k>0$, and does not affect energy or cash requirements. Thus the proposed profile admits affordable strictly beneficial offers. Affinity follows from the fixed physical rates and the owner energy model.
\end{proof}

\par\noindent\textit{Complexity Analysis of Algorithm~\ref{alg:recruit}.}\enspace
Each of the $M$ owners can serve any subset of the $K$ UEs, giving $2^{MK}$ assignments, including the empty assignment. With $F(S)$ and $A_k(S)$ tabulated for all $K2^M$ UE and RU-subset pairs, the service value and owner marginal contributions of a profile can be evaluated in $\mathcal O(MK)$ operations. For each fixed assignment, the individual-commitment LP in \eqref{eq:individual_lp} has at most $2K$ variables and $\mathcal O(M+K)$ constraints. Write $T_{\mathrm{LP}}(M,K)$ for its polynomial solution cost. Enumerating all assignments therefore costs $\mathcal O(2^{MK}T_{\mathrm{LP}}(M,K))$ in the continuous-time LP mode. With $N_\tau$ candidate time vectors, common commitment costs $\mathcal O(N_\tau MK2^{MK})$.

For each public schedule, computing $D_{\max}$ over all feasible profiles costs $\mathcal O(MK2^{MK})$. Given the precomputed group rates, evaluating one owner's alternative task subset takes $\mathcal O(K)$ operations. A cyclic pass over the $M$ owners, each considering at most $2^K$ subsets, thus costs $\mathcal O(MK2^K)$. Strict best-response updates increase the potential in \eqref{eq:potential}, so no profile is revisited and at most $2^{MK}-1$ such updates occur. Allowing a complete cyclic pass between updates gives $\mathcal O(MK2^{(M+1)K})$ per tariff candidate. If at most $N_\eta$ candidates are checked for each of the $N_\tau$ schedules, the three mechanisms together have the worst-case search complexity $\mathcal O\big(2^{MK}[T_{\mathrm{LP}}(M,K)+N_\tau MK(1+N_\eta2^K)]\big)$. In the discrete-time mode, replace $T_{\mathrm{LP}}(M,K)$ by $\mathcal O(N_\tau MK)$ when the same time grid is used for individual commitment. Rate-table preprocessing and construction of the supplied tariff-candidate sets are not included in this search bound.

\end{document}